# Separate supervision of semantic features in vision–language learning for lung nodules on computed tomography

Kento Sugimoto[a], Bowen Wang[b], Junya Sato[c], Naoki Mihara[a,d], Masatoshi Hori[c], Yuta Nakashima[b], Masahiro Yanagawa[d], Toshihiro Takeda[a]

[a] Department of Medical Informatics, Graduate School of Medicine, The University of Osaka, 2-2 Yamadaoka, Suita, Osaka 565-0871, Japan

[b] SANKEN, The University of Osaka, 8-1 Mihogaoka, Ibaraki, Osaka 567-0047, Japan

[c] Department of Artificial Intelligence in Diagnostic Radiology, Graduate School of Medicine, The University of Osaka, 2-2 Yamadaoka, Suita, Osaka 565-0871, Japan

[d] Department of Diagnostic and Interventional Radiology, Graduate School of Medicine, The University of Osaka, 2-2 Yamadaoka, Suita, Osaka 565-0871, Japan

**Corresponding author:** Kento Sugimoto, Department of Medical Informatics, Graduate School of Medicine, The University of Osaka, 2-2 Yamadaoka, Suita, Osaka 565-0871, Japan. Tel.: +81-6-6879-5900. E-mail: sugimoto.kento@hp-info.med.osaka-u.ac.jp

# Abstract

**Background and Objective:** Radiologists document nodule characteristics, such as spiculation and texture, in reports to inform malignancy assessment. Vision–language models typically align images with entire reports, so the findings share a single text representation. Whether supervising individual findings separately improves lesion-level computed tomography (CT) analysis remains unclear. This study aimed to compare finding-level supervision with report-level alignment using the same expert ratings and architecture.

**Methods:** Models were trained using radiologist ratings of seven findings and malignancy for 1,880 nodules in the LIDC-IDRI dataset. The proposed model matched a shared nodule representation against text descriptions of the classes of each finding. In the report-level model, the same findings were combined into a sentence and aligned with the nodule representation through contrastive learning; individual findings were predicted using linear probing. Patient-level malignancy classification was evaluated in an external institutional dataset of 232 patients (245 nodules) and LUNGx (60 patients). Performance was compared with that of a malignancy-only model and previous models. Six findings were evaluated in the institutional dataset using thoracic radiologist labels. Confidence intervals (CIs) were calculated using patient-level bootstrap resampling.

**Results:** The proposed model achieved malignancy areas under the receiver operating characteristic curve (AUROCs) of 0.824 (95% CI, 0.765–0.875) in the institutional dataset and 0.772 (95% CI, 0.645–0.891) in LUNGx, comparable to those of the malignancy-only model (0.803 and 0.780, respectively). Previous studies had AUROCs of 0.729–0.790 and 0.508–0.770, respectively. Across six findings, the proposed model achieved a mean AUROC of 0.838 (95% CI, 0.807–0.871), compared with 0.762 (95% CI, 0.727–0.802) for report-level alignment. The paired difference was 0.076 (95% CI, 0.048–0.103).

**Conclusions:** The proposed approach, which supervised each finding using its own class prompts, was associated with better external classification performance for individual nodule findings than the report-level model. Its malignancy classification performance was comparable to that of a malignancy-only model and competitive with that of previous models.

# 1. Introduction

Lung cancer remains the leading cause of cancer-related death [1,2], and computed tomography (CT) screening has reduced lung cancer mortality [3]. However, the increasing use of CT [4] has led to more pulmonary nodules being detected [5], increasing radiologists’ workload [6]. Many machine learning models have been developed to support pulmonary nodule assessment [7,8].

Radiologists characterize pulmonary nodules using semantic features, or descriptive characteristics such as spiculation, margin, and texture, that inform malignancy assessment [9,10]. Existing models have used semantic features, deep image features, or both [9]. Models that use semantic features as inputs are interpretable but require radiologists to rate these features each time they are applied [9,11]. In contrast, models based on deep image features require no such input but typically provide only a malignancy score, without identifying the underlying findings [12,13]. Semantic features can also serve as supervision during training rather than as inputs during inference [14]. Models trained in this way require only images at inference but can still predict individual findings alongside malignancy scores. However, when findings are represented only as class labels, their descriptive text is lost. Representing findings as text may allow models to use the language knowledge encoded in pretrained text encoders [15]. Text also reflects the format in which radiologists document findings in clinical reports.

Vision–language models learn from paired images and text, including radiology reports, using text as a source of weak supervision [15,16]. This approach has also been extended to CT [17]. Most such models align images with entire reports. Even models that decompose reports into sentences, entities, or regions generally learn within a shared embedding space. Thus, neither approach explicitly preserves the structure of individual findings during supervision [18]. In pulmonary nodule assessment, CLIP-Lung and Nodule-CLIP used semantic features from the Lung Image Database Consortium and Image Database Resource Initiative (LIDC-IDRI) dataset as textual knowledge to guide malignancy prediction [19,20]. Zhuang et al. converted semantic features into report-style sentences and aligned them with CT images through contrastive learning [9]. This approach improved lung cancer prediction across external cohorts and enabled findings to be predicted from image embeddings. However, the authors noted that representing all findings in a single embedding could allow some findings to overshadow others and suggested more granular alignment as future work [9].

Supervising each finding separately may address this limitation. In chest radiograph analysis, RadPRISM separated supervision by concept and, using matched encoders, outperformed whole-report alignment in classifying findings such as pleural effusion and pneumothorax [18]. However, whether this benefit extends to volumetric imaging, such as CT, remains unclear [18].

Finding-level supervision requires structured findings, which can be extracted from reports using natural language processing [21,22]. The expert ratings in the LIDC-IDRI dataset provide a readily available source of structured findings [23]. Using the same expert ratings and model architecture, this study compared finding-level supervision with report-level alignment in pulmonary nodule assessment on CT. In finding-level supervision, a shared nodule representation was matched against text descriptions of the classes for each finding, whereas in report-level alignment, the same findings were combined into a single sentence and aligned with the nodule representation through contrastive learning. Finding classification was evaluated in an external institutional dataset using radiologist-assigned labels, while malignancy prediction was assessed in two external datasets and compared with several existing models. This comparison was designed to examine the effect of how expert findings are represented as supervisory information rather than to introduce a new model architecture.

# 2. Methods

## 2.1 Study Design and Compliance

This retrospective study was conducted and reported in accordance with the 2024 update of the Checklist for Artificial Intelligence in Medical Imaging (CLAIM) [24]. The study protocol was approved by the University of Osaka Hospital Ethical Review Board (approval number: 25012(T2); April 23, 2025). Informed consent was waived because of the retrospective design.

## 2.2 Datasets

### Training Dataset: LIDC-IDRI

The LIDC-IDRI dataset [23] was used to develop the models. It comprises 1,018 chest CT scans from 1,010 patients. For each nodule measuring 3 mm or larger, up to four radiologists independently delineated the nodule and rated seven findings (subtlety, lobulation, sphericity, margin, spiculation, texture, and calcification) and its likelihood of malignancy. The annotations were grouped by nodule using the pylidc library [11]. Nodules annotated by at least two radiologists were included, without additional restrictions on slice thickness, nodule size, or malignancy. The resulting analysis set comprised 1,880 nodules from 796 patients (803 scans; Supplementary Fig. S1).

### External Validation Dataset 1: LUNGx

The official test set of the LUNGx Challenge [25] was used for external validation. It comprised 73 nodules (36 malignant and 37 benign) from 60 diagnostic CT scans, with the nodule sizes approximately matched between the two classes. Malignancy was confirmed pathologically, whereas benignity was established by stability for at least 2 years or resolution on follow-up imaging. The 10 calibration cases, for which labels had been released before the test set, were excluded.

### External Validation Dataset 2: Institutional Dataset

Chest CT reports from the University of Osaka Hospital dated 2016–2024 were automatically screened [21] to identify pulmonary nodules measuring 5–30 mm. The corresponding examination was designated as the patient's index CT (Supplementary Methods S1). Malignant cases were defined as those with a pathologically confirmed diagnosis of primary lung cancer within 12 months after the index CT. Benign cases were defined as those without a malignant diagnosis in the institutional records for at least 1 year. All 116 malignant cases and an equal number of randomly selected benign cases were included, yielding 232 patients with 245 nodules (Supplementary Fig. S1).

Six findings were annotated for each nodule: spiculation, margin, texture, lobulation, sphericity, and calcification. Subtlety was not annotated because it reflects the difficulty of detecting a nodule rather than its morphology [26]. Detection difficulty depends on imaging acquisition conditions and whether readers are actively searching for nodules. In this dataset, slice thickness ranged from 0.25 to 5 mm (Supplementary Table S1), and the nodule locations were provided to the radiologists. Two thoracic radiologists with 25 and more than 30 years of experience reviewed the CT images together and assigned labels by consensus. The findings were defined according to the LIDC-IDRI annotation scheme rather than the original radiology report terminology to ensure consistency between the reference and training labels. Five findings were assigned binary labels, whereas texture was assigned one of three classes (ground-glass, part-solid, or solid). The radiologists were blinded to the pathological diagnoses and model outputs.

## 2.3 Model Architecture

The model predicted seven findings and malignancy from a shared nodule representation (Fig. 1). The model did not detect nodules; instead, nodule centers were provided as inputs. For LIDC-IDRI and LUNGx, the centers were obtained from the reference annotations. Because clinical CT images do not routinely include such annotations, the centers in the institutional dataset were derived from nnU-Net segmentations [27] and reviewed by the two radiologists (Supplementary Methods S2). After resampling the images to an isotropic resolution of 1 mm, nine two-dimensional views of each nodule were extracted: axial, coronal, sagittal, and six oblique views. A 50 × 50 mm region centered on the nodule was cropped from each view, resized to 224 × 224 pixels, and encoded using the image encoder of OpenAI’s CLIP ViT-B/16 model [15], implemented in OpenCLIP [28]. The last six Transformer blocks were fine-tuned. The view embeddings were aggregated using attention-based multiple instance learning (MIL) pooling [29] and a fusion layer to generate the nodule representation, V. A projection head mapped V to an L2-normalized embedding, z, which was shared across all findings.

Each finding was predicted by matching z against text descriptions of the corresponding classes. Each class was represented by a single sentence, termed a class prompt (Supplementary Table S2), and encoded by the CLIP text encoder, which was fine-tuned jointly with the image encoder. For each finding, the cosine similarities between z and the class-prompt embeddings were divided by a fixed temperature of 0.07 and converted into class probabilities using a softmax function. Texture had three classes, whereas the other findings and malignancy had two classes each. Because the model was trained using finding labels, the class-prompt embeddings effectively served as the classifier weights for each finding.

## 2.4 Training Details

**Reference Labels.** Training labels were derived from the LIDC-IDRI reader ratings, averaged across the radiologists who annotated each nodule. Soft labels were generated by rescaling the mean rating from the 1–5 scale to a 0–1 range using the formula (mean rating − 1)/4. These values served as the target probabilities for the positive class. Binary labels were assigned as positive when the mean rating was 3.5 or higher. The proposed model was trained using soft labels, whereas binary labels were used to generate the report-level sentences and for linear probing (Section 2.5).

**Loss Function and Optimization.** Each of the eight outputs was trained using a multiclass asymmetric loss function that accommodates soft targets [30]. Class weights and focusing parameters were specified separately for each output (Supplementary Table S3). The total loss was calculated as:

$$L = \frac{\lambda L_{\text{mal}} + \sum_{f=1}^{N_f} L_f}{\lambda + N_f}$$

where $L_{\text{mal}}$ and $L_f$ denote the losses for malignancy and finding $f$, respectively, and $N_f = 7$ is the number of findings. The malignancy weight, $\lambda$, was set to 2 based on validation performance in LIDC-IDRI. Models were trained using the AdamW optimizer for up to 20 epochs, with a batch size of 32 and a sampler weighted by malignancy ratings (Supplementary Methods S3).

**Model Selection and Inference.** Five-fold cross-validation was performed on LIDC-IDRI, with patients assigned to separate folds. For each fold, the checkpoint with the highest validation AUROC for malignancy was retained. Following Zhuang et al. [9], beta calibration [31] was fitted to the validation nodules in each fold and used to calibrate the malignancy probabilities predicted by that fold's model. The calibrated probabilities were then averaged across the models of the five folds. For patient-level evaluation, the highest nodule-level score within each patient was used as the patient-level score. For findings, the uncalibrated probabilities from the models of the five folds were averaged.

## 2.5 Controlled Comparisons and Models from Previous Studies

**Malignancy-Only Model.** To distinguish the contribution of the model backbone from that of finding-level supervision, a malignancy-only model was trained. This model shared the backbone, MIL pooling, training data, and training settings of the proposed model but was trained to predict malignancy alone using a linear classification head, without finding-level or text supervision (Supplementary Methods S4).

**Report-Level Alignment.** To examine the effect of separating supervision by finding, a report-level model was trained by replacing finding-level supervision with alignment to a single sentence describing all findings. The sentence consisted of one phrase per finding, arranged in a fixed order and selected according to the binary labels (Supplementary Table S4). All other training conditions were identical to those of the proposed model. The sentence embedding and nodule embedding, z, were aligned using the symmetric contrastive loss employed in CLIP [15]. Only the paired sentence was treated as a positive example for each nodule; all other nodules in the batch were treated as negatives, even when their sentences were identical. Malignancy was trained using the same class-prompt loss as in the proposed model. Because the report-level model was not trained to classify individual findings, finding predictions were obtained through linear probing. The nodule representation, V, was frozen, and a logistic regression classifier was fitted for each finding using the LIDC-IDRI training data with binary labels (Supplementary Methods S5).

**Models from Previous Studies.** Malignancy prediction was also compared with that of models from previous studies (Supplementary Methods S4). The image-only models included a three-dimensional ResNet-18 initialized with Med3D pretrained weights [32] and Cross-ViT [33]. For the vision–language model developed by Zhuang et al. [9], the publicly available checkpoint trained on the National Lung Screening Trial (NLST) and LIDC-IDRI datasets was evaluated. To compare models trained on the same dataset, this model was also retrained using LIDC-IDRI alone and its original training settings.

## 2.6 Evaluation and Statistical Analysis

**Evaluation Metrics.** The area under the receiver operating characteristic curve (AUROC) was the primary performance metric. Malignancy classification was evaluated at the patient level in LUNGx and the institutional dataset. The area under the precision–recall curve (AUPRC) was also reported for malignancy classification. The six findings other than subtlety were evaluated at the nodule level in the institutional dataset. For texture, the macro-averaged one-versus-rest AUROC was calculated. The six findings were summarized using their mean AUROC. Decision thresholds were not optimized. For descriptive error analysis only, the averaged scores for the binary findings were additionally calibrated using LIDC-IDRI validation predictions and dichotomized at 0.5 (Supplementary Methods S6). Texture was assigned to the class with the highest predicted score. This cutoff was not intended as a recommended operating threshold.

**Statistical Analysis.** The 95% CIs were estimated using patient-level bootstrap resampling with 1,000 replicates and the percentile method. All nodules belonging to each sampled patient were included in the corresponding replicate. To calculate the mean AUROC across the six findings, the AUROC for each finding was calculated within each replicate, and the six values were then averaged. The paired difference between the proposed model and the report-level model was estimated using the same bootstrap replicates. Differences in malignancy performance between models were not estimated, and no hypothesis tests were performed. The CIs reflect sampling variation among patients in the external datasets and do not account for variation arising from model training.

# 3. Results

## 3.1. Study Datasets

The analysis included 1,880 nodules from 796 patients in LIDC-IDRI, 245 nodules from 232 patients in the institutional dataset, and 73 nodules from 60 patients in LUNGx, including 30 patients with malignant nodules (Supplementary Fig. S1). Dataset characteristics and the distributions of finding labels are summarized in Table 1. CT slice thickness is reported in Supplementary Table S1.

## 3.2. Malignancy Prediction

Table 2 summarizes patient-level malignancy prediction in the two external datasets. In the institutional dataset, the proposed model achieved an AUROC of 0.824 (95% CI, 0.765–0.875) and an AUPRC of 0.815 (95% CI, 0.734–0.887). In LUNGx, the corresponding values were 0.772 (95% CI, 0.645–0.891) and 0.809 (95% CI, 0.673–0.920). The malignancy-only model, which shared the backbone but received no finding-level or text supervision, achieved similar AUROCs: 0.803 in the institutional dataset and 0.780 in LUNGx. The published checkpoint from Zhuang et al., which was trained on NLST and LIDC-IDRI, achieved AUROCs of 0.790 and 0.770 in the institutional dataset and LUNGx, respectively. When retrained using LIDC-IDRI alone, the model achieved AUROCs of 0.786 and 0.733, respectively. The image-only models achieved AUROCs of 0.753 and 0.684 for Med3D and 0.729 and 0.508 for Cross-ViT in the institutional dataset and LUNGx, respectively. The CIs were wide for LUNGx, which included only 60 patients.

## 3.3. Finding Classification

In the institutional dataset, the proposed model achieved a mean AUROC of 0.838 (95% CI, 0.807–0.871) across the six findings (Table 3). Individual AUROCs ranged from 0.747 for sphericity to 0.935 for margin. The CI was widest for calcification, which had only 10 positive nodules (95% CI, 0.627–0.919).

## 3.4. Finding-Level versus Report-Level Supervision

Table 4 compares the proposed model with the report-level model. The report-level model, which generated finding predictions through linear probing, achieved a mean AUROC of 0.762 (95% CI, 0.727–0.802) across the six findings. The paired difference from the proposed model was 0.076 (95% CI, 0.048–0.103). AUROCs for individual findings are presented in Supplementary Table S5.

## 3.5. Error Examples

For texture classification, the predicted class agreed with the radiologist-assigned label for 181 of 245 nodules (73.9%). Of the 64 misclassified nodules, 63 involved the part-solid class; only one nodule was misclassified between the ground-glass and solid classes (Supplementary Table S6). Fig. 2 shows four misclassified nodules near category boundaries. Two were near the boundary between ground-glass and part-solid texture, with one misclassified in each direction. The other two examples involved sphericity and margin and showed nodules abutting the pleura.

# 4. Discussion

## 4.1. Principal Findings

With the same architecture and expert ratings, the proposed approach, which supervised each finding using its own class prompts, was associated with higher external finding-classification performance than the report-level model. Malignancy performance was similar to that of a model trained using malignancy labels alone and was competitive with that of models from previous studies.

Contrastive image–text learning tends to rely on features that best distinguish positive pairs from negative pairs and may fail to capture fine-grained or compositional information [34]. In radiology, this limitation has been attributed to individual findings being diluted by the larger volume of information in reports [18]. However, in the present comparison, the report-level text contained only the same findings in a fixed order, yet the performance difference persisted. Thus, the limitations of a single report-level representation may not be attributable solely to dilution by unrelated text. Within a single sentence, findings may compete for the visual cues that distinguish one nodule from another. Findings with few positive cases may therefore contribute less to model training. Finding-level supervision assigns a separate target and decision boundary to each finding, allowing each to be learned across all nodules. Part of the observed difference may therefore reflect how finding probabilities are generated rather than differences in the image representation alone (Section 4.4).

These results suggest that the benefits of separating supervision, as reported for chest radiographs [18], may also extend to lesion-level CT analysis. This is consistent with other studies of finding-, concept-, or region-level supervision [35,36]. The performance difference observed here was smaller than that reported for RadPRISM [18]. In chest radiographs, findings occur in different regions of the overall image, and RadPRISM also routes visual features separately for each concept. In the present study, all findings described the same lesion, the model input was a crop centered on the nodule, and the comparison varied the form of supervision rather than the visual pathway. These design differences may partly explain the smaller performance difference. Conversely, free-text supervision has outperformed structured labels when radiology reports contained more information than the labels [37]. In the present comparison, both forms of supervision were derived from the same expert ratings.

## 4.2. Error Patterns and Reference Standard

Texture classification errors clustered near category boundaries and predominantly involved the part-solid class (Supplementary Table S6), which has been reported to be difficult for automated methods to classify [38]. Fig. 2 shows similar errors near the category boundaries for sphericity and margin. Radiologists also do not always agree on which side of these boundaries a nodule falls. In LIDC-IDRI, readers assigned ratings on opposite sides of the training-label cutoff for 14.7% to 57.2% of nodules, depending on the finding (Supplementary Table S7). For nodule type, disagreements among radiologists have been reported to concern mainly the presence and size of solid components [39]. Training labels were derived by averaging reader ratings and applying fixed cutoffs, whereas institutional labels assigned each nodule to a single category by consensus. Therefore, some errors near category boundaries may reflect the difficulty of dividing continuous morphologic features into discrete categories. Image presentation may also have contributed. The model received nine two-dimensional views through the nodule center, whereas radiologists can assess contiguous slices and multiplanar reconstructions. A vessel continuous with a nodule may resemble a solid component in a single view, and the nine views may not fully capture these three-dimensional relationships. Moreover, at the input resolution, a solid component measuring only a few millimeters occupied less than one image patch. This may partly explain why part-solid nodules with small solid components were classified as ground-glass nodules (Fig. 2).

### 4.3. Malignancy Prediction

The similar performance of the proposed and malignancy-only models suggests that malignancy prediction may depend largely on the backbone and training setup rather than on finding-level supervision. Nevertheless, the proposed model also generated finding predictions alongside malignancy predictions. LIDC-IDRI malignancy labels were based on subjective radiologist ratings rather than pathological confirmation, whereas malignancy in the external datasets was pathologically confirmed. Thus, the model was evaluated against a reference standard that differed from its training target.

### 4.4. Limitations, Future Work, and Conclusions

This study has some limitations. First, the two approaches differed in both implementation and the form of supervision, including in how finding probabilities were generated. The proposed model used similarities to learned class prompts, whereas the report-level model used logistic regression classifiers fitted to its image features. Therefore, the difference reported in Table 4 may not reflect the form of supervision alone. Second, the models were trained using LIDC-IDRI alone, and the external datasets were small. The institutional dataset was obtained from a single center, and its consensus labels precluded assessment of interobserver agreement. Third, the structured findings were derived from expert ratings; whether similar results would be obtained using findings extracted from radiology reports by large language models was not examined. The model's finding representation was also limited to predefined categories. Moreover, because the model predicted findings and malignancy in parallel from a shared representation, it does not indicate the contribution of individual findings to malignancy prediction.

Large language models may enable the efficient extraction of finding-level labels from free-text radiology reports [22]. Combined with nodule matching and expert verification, this approach could extend finding-level supervision to larger lesion-level CT datasets.

In conclusion, with the same expert ratings and architecture, the proposed approach, which supervised each finding using its own class prompts, was associated with better external finding-classification performance than the report-level model. Malignancy performance was similar to that of a malignancy-only model and was competitive with that of models from previous studies. Separately supervising semantic features may improve the ability of lesion-level vision–language models to classify individual findings.

## Acknowledgements

The authors acknowledge the National Cancer Institute and the Foundation for the National Institutes of Health, and their critical role in the creation of the free publicly available LIDC/IDRI Database used in this study. The LUNGx dataset was obtained from The Cancer Imaging Archive (TCIA); we acknowledge the SPIE, the NCI, the AAPM, and The University of Chicago, which sponsored the dataset.

**Ethical approval.** This retrospective study was approved by the University of Osaka Hospital Ethical Review Board (permission number 25012(T2); approved on April 23, 2025). Informed consent was waived owing to the retrospective nature of the study, and patients were given the opportunity to opt out. The study was conducted in accordance with the Ethical Guidelines for Medical and Biological Research Involving Human Subjects. LIDC-IDRI and LUNGx are publicly available de-identified datasets.

**Funding.** This work was supported by JSPS KAKENHI Grant Number JP25K18677, and partially supported by the Uehara Memorial Foundation. The funders had no role in the study design; collection, analysis, and interpretation of data; writing of the report; or the decision to submit the article for publication.

**Declaration of competing interests.** The authors declare that they have no known competing financial interests or personal relationships that could have appeared to influence the work reported in this paper.

## CRediT authorship contribution statement

**Kento Sugimoto:** Conceptualization, Methodology, Software, Formal analysis, Investigation, Data curation, Visualization, Writing – original draft, Funding acquisition. **Bowen Wang:** Methodology, Writing – review and editing. **Junya Sato:** Resources, Data curation, Writing – review and editing. **Naoki Mihara:** Data curation, Investigation, Methodology, Validation, Writing – review and editing. **Masatoshi Hori:** Resources, Writing – review and editing. **Yuta Nakashima:** Methodology, Writing – review and editing. **Masahiro Yanagawa:** Data curation, Investigation, Methodology, Validation, Writing – review and editing. **Toshihiro Takeda:** Supervision, Project administration, Resources, Writing – review and editing.

## Data availability

LIDC-IDRI and LUNGx are publicly available from The Cancer Imaging Archive [40–42]. The institutional dataset is not publicly available because of patient privacy; it may be made available from the corresponding author upon reasonable request, subject to approval by the institutional ethics committee. The code for training and inference is available at https://github.com/kento1109/pnvlm-separate-supervision, and the trained model weights are available at https://doi.org/10.5281/zenodo.24523362.

## Declaration of generative AI and AI-assisted technologies in the manuscript preparation process

During the preparation of this work, the authors used Claude (Anthropic) in order to assist with English-language formulation and refinement based on the concepts and structure developed by the authors. After using this tool, the authors reviewed and edited the content as needed and take full responsibility for the content of the published article.

# Tables

## Table 1. Characteristics of the study datasets

| Characteristic | LIDC-IDRI | Institutional dataset | LUNGx |
|---|---|---|---|
| Role | Training and validation (five-fold cross-validation) | External evaluation (finding and malignancy classification) | External evaluation (malignancy classification) |
| Patients | 796 | 232 | 60 |
| Nodules | 1,880 | 245 | 73 |
| **Malignancy** | | | |
| Reference standard | Radiologist ratings (mean ≥ 3.5) | Pathology (malignant); follow-up of ≥ 1 year (benign) | Pathology or follow-up |
| Malignant nodules | 448 (23.8%) | 127 (51.8%) | 36 (49.3%) |
| Patients with malignant nodules | — | 116 (50.0%) | 30 (50.0%) |
| **Findings (positive class)** | | | |
| Spiculation, present | 101 (5.4%) | 36 (14.8%)[a] | — |
| Margin, well-defined | 1,429 (76.0%) | 131 (53.5%) | — |
| Lobulation, present | 84 (4.5%) | 217 (88.6%) | — |
| Sphericity, round | 1,359 (72.3%) | 125 (51.0%) | — |
| Calcification, present | 142 (7.6%)[b] | 10 (4.1%) | — |
| Subtlety, obvious | 1,333 (70.9%) | — | — |
| Texture, ground-glass/part-solid/solid | 72 (3.8%)/415 (22.1%)/1,393 (74.1%) | 32 (13.1%)/83 (33.9%)/130 (53.1%) | — |

Values are numbers (percentages) of nodules unless otherwise indicated. LIDC-IDRI finding labels were derived from the mean radiologist ratings and converted to binary labels (positive when the mean rating was ≥ 3.5). Texture was classified as ground-glass (mean rating < 1.5), part-solid (mean rating ≥ 1.5 and < 4.5), or solid (mean rating ≥ 4.5). Institutional finding labels were assigned by two thoracic radiologists through consensus. LUNGx had no finding labels. [a]One nodule had no spiculation label (n = 244). [b]A total of 191 nodules (10.2%) with discordant calcification ratings had no calcification label.

## Table 2. Patient-level malignancy prediction in the external datasets

| Model | Training data | Institutional dataset AUROC | Institutional dataset AUPRC | LUNGx AUROC | LUNGx AUPRC |
| --- | --- | --- | --- | --- | --- |
| Proposed model | LIDC-IDRI | 0.824 (0.765–0.875) | 0.815 (0.734–0.887) | 0.772 (0.645–0.891) | 0.809 (0.673–0.920) |
| *Controlled comparison* | | | | | |
| Malignancy-only model | LIDC-IDRI | 0.803 (0.739–0.855) | 0.794 (0.713–0.868) | 0.780 (0.653–0.895) | 0.815 (0.689–0.921) |
| *Models from previous studies* | | | | | |
| Zhuang et al., published checkpoint[a,b] | NLST and LIDC-IDRI | 0.790 (0.733–0.846) | 0.776 (0.699–0.849) | 0.770 (0.642–0.889) | 0.813 (0.688–0.926) |
| Zhuang et al., retrained model[a] | LIDC-IDRI | 0.786 (0.731–0.839) | 0.770 (0.690–0.852) | 0.733 (0.611–0.855) | 0.746 (0.589–0.894) |
| Med3D (3D ResNet-18) | LIDC-IDRI | 0.753 (0.692–0.814) | 0.718 (0.630–0.808) | 0.684 (0.539–0.815) | 0.752 (0.607–0.868) |
| Cross-ViT | LIDC-IDRI | 0.729 (0.666–0.792) | 0.697 (0.609–0.792) | 0.508 (0.371–0.639) | 0.549 (0.396–0.721) |

Values are point estimates (95% CIs). The patient-level score was defined as the maximum nodule-level score within each patient (institutional dataset, 232 patients; LUNGx test set, 60 patients). The proposed model, malignancy-only model, and retrained Zhuang et al. model were each evaluated as ensembles of the models of the five folds, with calibration performed separately for each fold (Section 2.4). Med3D and Cross-ViT were evaluated as single, uncalibrated models. AUPRC was calculated as average precision. The 95% CIs were estimated using patient-level bootstrap resampling (1,000 replicates; percentile method). Differences between models were not estimated. [a]Developed to predict a lung cancer diagnosis within 1 year; the predicted probability was used as the malignancy score. [b]Trained on NLST and LIDC-IDRI by the original authors.

### Table 3. Finding classification in the institutional dataset

| Finding | AUROC (95% CI) |
| --- | --- |
| Spiculation | 0.836 (0.757–0.906) |
| Margin | 0.935 (0.901–0.963) |
| Texture | 0.888 (0.855–0.921) |
| Lobulation | 0.840 (0.766–0.900) |
| Sphericity | 0.747 (0.685–0.807) |
| Calcification | 0.783 (0.627–0.919) |
| Mean across the six findings | 0.838 (0.807–0.871) |

Nodule-level evaluation of the proposed model (245 nodules; 244 for spiculation). Finding probabilities were obtained from the trained class prompts and averaged across the models of the five folds without calibration. For texture, the macro-averaged one-versus-rest AUROC across the three classes is reported.

The 95% CIs were estimated by patient-level bootstrap resampling (1,000 replicates; percentile method). For the mean, the six AUROCs were averaged within each replicate. The numbers of positive and negative nodules are provided in Table 1.

## Table 4. Finding classification with finding-level supervision versus report-level alignment

| Model | Supervision of findings | Finding prediction | Mean AUROC across the six findings (95% CI) |
| --- | --- | --- | --- |
| Proposed model | Finding-level (class prompts for each finding) | Trained class prompts | 0.838 (0.807–0.871) |
| Report-level model | One sentence describing all findings | Linear probe | 0.762 (0.727–0.802) |
| Paired difference (proposed model − report-level model) | | | 0.076 (0.048–0.103) |

Institutional dataset (245 nodules). Both models used the same backbone, MIL pooling, training data, and malignancy loss. The proposed model was trained using soft labels, whereas the report-level sentences were composed from binary labels. For the report-level model, finding probabilities were obtained using logistic regression classifiers fitted to its frozen nodule representations and trained on LIDC-IDRI data (linear probing). Therefore, the comparison also reflects a difference in the finding-prediction step. The paired difference was estimated using the same patient-level bootstrap replicates (1,000 replicates; percentile method).

# Figure captions

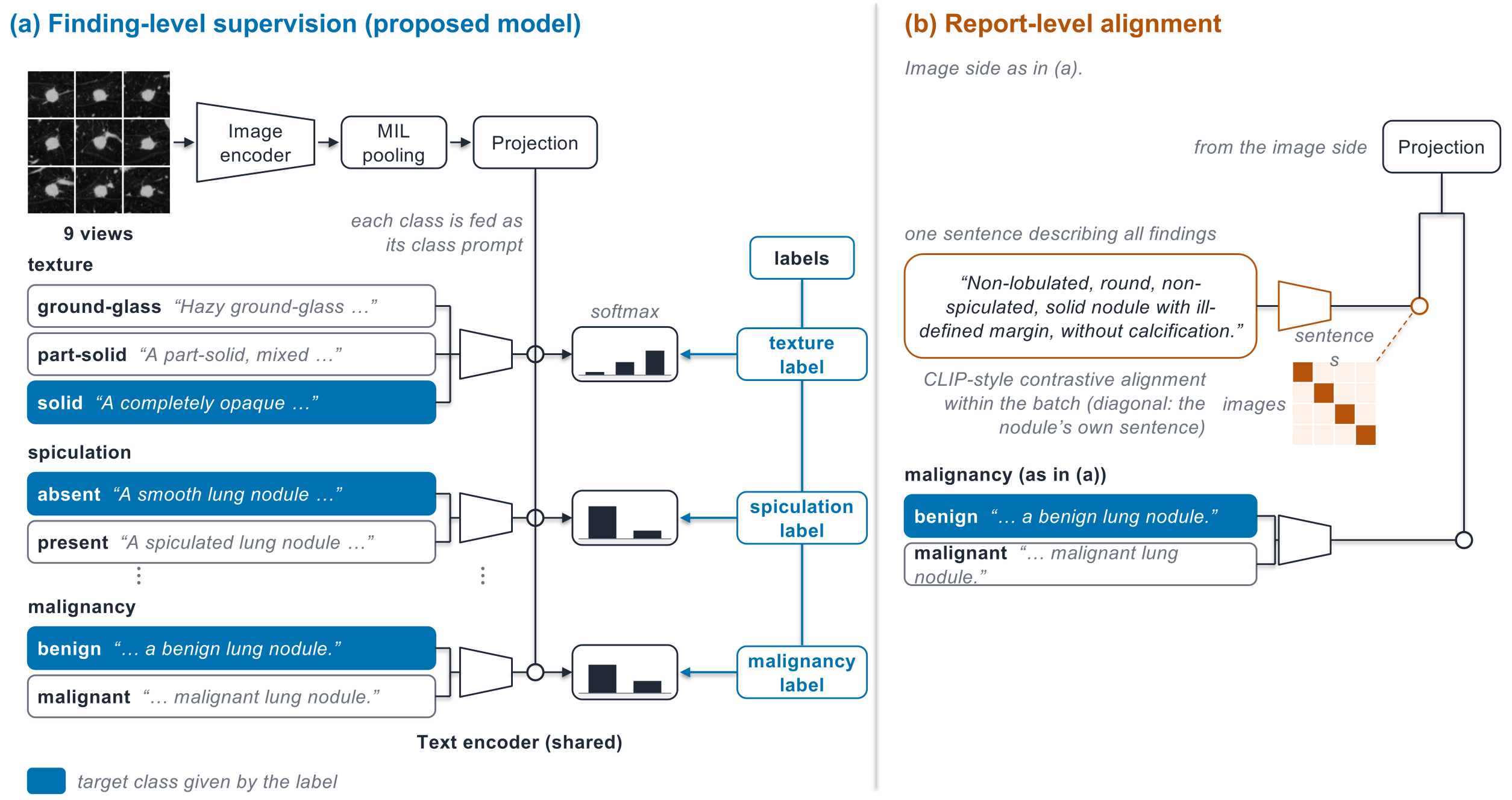

**Fig. 1.** Overview of the proposed and report-level models. (a) Proposed model. Nine two-dimensional views of the nodule are encoded by the image encoder and aggregated using attention-based MIL pooling,

followed by a projection head. Each class for each finding and for malignancy is represented by a sentence (class prompt) and encoded by a shared text encoder. For each finding, the similarities between the image embedding and the class-prompt embeddings are converted into class probabilities using a softmax function and compared with the corresponding label. Filled boxes indicate the target classes. (b) Report-level model. The image-processing pathway is the same as in (a). All findings are combined into a single sentence, which is aligned with the image embedding through CLIP-style contrastive learning within each batch. The diagonal of the similarity matrix identifies the matching image–sentence pairs. Malignancy is trained as in (a). The image and text encoders are initialized with OpenAI CLIP ViT-B/16.

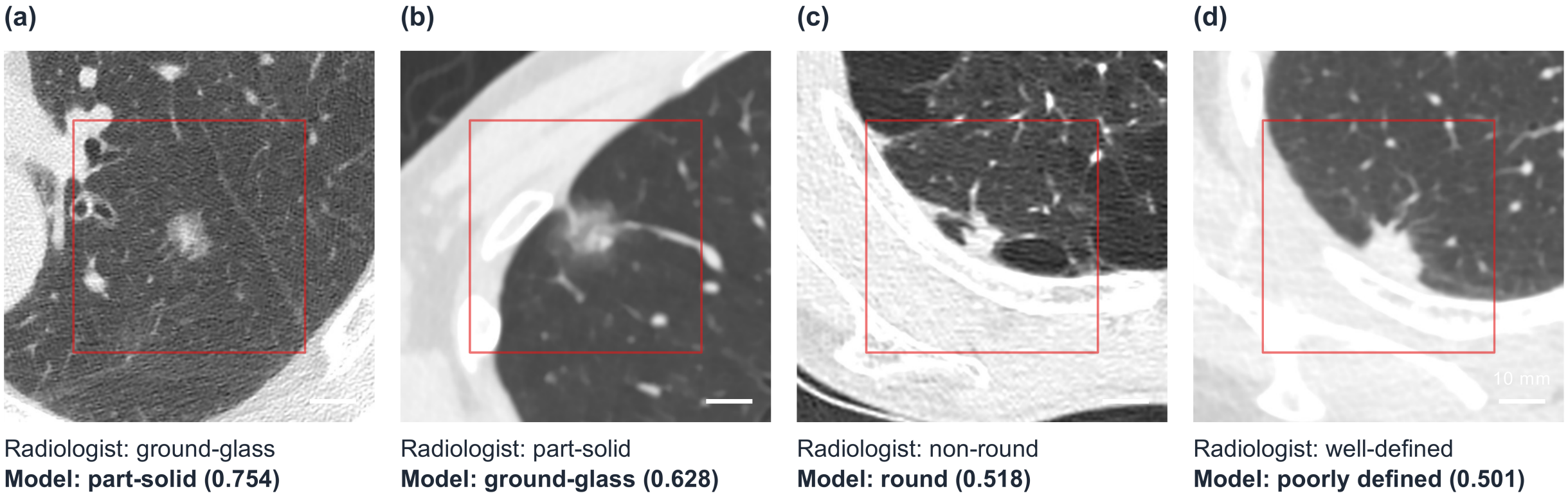

**Fig. 2.** Misclassified nodules near category boundaries in the institutional dataset. Each panel shows the axial CT slice through the nodule center, displayed with an 80 × 80 mm field of view (lung window; level, −600 HU; width, 1,500 HU), together with the radiologist-assigned label and model prediction. Red squares indicate the region used as model input (50 × 50 mm). Scale bar, 10 mm. (a, b) Texture classifications near the boundary between ground-glass and part-solid nodules: (a) a ground-glass nodule predicted as part-solid and (b) a part-solid nodule predicted as ground-glass. (c, d) Nodules abutting the pleura: (c) a non-round nodule predicted as round and (d) a nodule with a well-defined margin predicted as having a poorly defined margin. Values in parentheses indicate the score for the predicted class without calibration for texture and the calibrated probability of the predicted class for sphericity and margin (Section 2.6).

# Supplementary Material

## Supplementary Methods S1. Selection of the institutional dataset

To avoid bias toward particular periods, chest CT reports (plain or contrast-enhanced) from the University of Osaka Hospital dated between January 1, 2016, and December 31, 2024, were scanned in random order. When a report documented a pulmonary nodule of 5–30 mm, that examination was designated as the patient's index CT. Nodules were identified with a method for extracting clinical terms from radiology reports developed in our previous work [1]. Each patient was included once, and scanning stopped when 1000 patients had been included. Patients were excluded when multiple nodules in the same lobe prevented the diagnosis from being linked to a specific nodule (n = 337) or when images could not be retrieved (n = 25). This left 638 patients (Supplementary Fig. S1).

Malignant cases were those with primary lung cancer confirmed pathologically by biopsy or surgical resection within 12 months of the index CT examination. Cases confirmed later were excluded (n = 22) because of the risk of interval cancer or the absence of morphological features at the time of the index scan. Metastatic tumors and cases with indeterminate pathology were also excluded (n = 16). Benign cases were those without a malignant diagnosis in institutional records for at least 1 year after the index CT examination. This yielded 116 malignant and 484 benign candidates.

Malignant cases and an equal number of randomly selected benign cases were included. The final dataset comprised 232 patients (116 malignant and 116 benign) with 245 nodules (127 malignant and 118 benign).

## Supplementary Methods S2. Model input and architecture details

Nodule centers were provided rather than detected by the model. They were derived from the radiologist contours in LIDC-IDRI and from the coordinates provided with LUNGx. Because clinical CT images do not routinely include such annotations, centers in the institutional dataset were derived from nnU-Net segmentations [2] reviewed and corrected by the two radiologists who assigned the finding labels.

The nine views comprised the axial, coronal, and sagittal planes through the nodule center and six oblique planes. The oblique planes were obtained by rotating the volume by 45° within each of the three coordinate planes and taking two orthogonal sections from each rotated volume. Rotation used third-order spline interpolation. A 50 × 50-pixel region (50 × 50 mm) centered on the nodule was cropped from each view. During training, the crop center was randomly shifted by up to ±5 pixels. Crops were resized to 224 × 224 pixels and normalized using ImageNet statistics.

The MIL pooling used non-gated tanh attention with a hidden dimension of 384, and the attention weights were normalized across the nine views. The fusion layer consisted of a linear layer, layer normalization, and dropout (rate, 0.1). The projection head consisted of a linear layer, layer normalization, GELU activation, and a second linear layer.

## Supplementary Methods S3. Training details

**Labels.** For texture, the soft value was placed on a three-class axis (ground-glass, part-solid, and solid) and divided between the two adjacent classes by linear interpolation. Binary texture labels were assigned from the mean rating: ground-glass below 1.5, part-solid from 1.5 to below 4.5, and solid at 4.5 or higher. For calcification, a nodule was labeled present when all readers rated it present and absent when all readers rated it absent. Nodules with discordant calcification ratings were excluded from the calcification loss. A label was defined only when at least two readers had rated the finding; otherwise it was treated as missing and excluded from the loss of that finding. All nodules in the analysis set had a malignancy label. The class order of every label was aligned with the corresponding class prompts.

**Loss.** A probability margin of 0.05 was applied to the negative term for all outputs. One focusing parameter was set for each class and was shared by the positive and negative terms.

**Optimization and augmentation.** The weighted sampler drew training nodules with replacement, and the number of draws per epoch was twice the number of training nodules. Each nodule was weighted by $1/\sqrt{n}$, where n was the number of training nodules in the same category of mean malignancy rating rounded to the nearest integer. The weight decay was 0.05. The learning rate followed a one-cycle schedule. It rose linearly during the first 10% of training and then decreased by cosine annealing. The maximum learning rate was $1.0 \times 10^{-5}$ for the MIL pooling, fusion layer, and projection head, and $1.0 \times 10^{-6}$ for the fine-tuned image encoder blocks and the text encoder. Gradient clipping and mixed precision were not used. In addition to the positional jitter, training augmentation consisted of horizontal flipping (probability, 0.5), rotation by a random angle between −5° and 5°, an additive intensity shift between −0.05 and 0.05 (probability, 0.5), and Gaussian noise with a standard deviation of 0.01 (probability, 0.3), after which intensities were clipped to [0, 1]. No augmentation was applied during validation.

**Implementation.** All experiments were implemented in Python 3.11 using PyTorch 2.5.1 with CUDA 12.1, open-clip-torch (version 3.2.0), MONAI (version 1.5.2), and SciPy (version 1.17.0). Training was performed on a single NVIDIA RTX A6000 GPU.

## Supplementary Methods S4. Comparison models

Cross-ViT fuses local features from a convolutional network with global features from a Transformer. The malignancy-only model and the retrained model of Zhuang et al. were ensembles of five fold models and were calibrated with the same fold-wise procedure as the proposed model. Med3D and Cross-ViT were each evaluated as a single model trained on LIDC-IDRI, without calibration.

The malignancy-only model used the same multiclass asymmetric loss and soft malignancy labels as the proposed model. The Med3D model was initialized with the publicly released ResNet-18 weights of MedicalNet (https://github.com/Tencent/MedicalNet) and trained with binary malignancy labels (mean rating ≥ 3.5). Its training data were split 80:20 at the nodule level. Cross-ViT was implemented with the code released by its authors (https://github.com/tipyan/benign-and-malignant-classification), with a squeeze-and-excitation ResNet-50 (SE-ResNet-50) convolutional branch and an ImageNet-pretrained ViT-B/32 branch from the timm library. The data loading was adapted to read our LIDC-IDRI nodule volumes and binary malignancy labels (mean rating ≥ 3.5). Following the original input format, the axial slice through the nodule center and its two adjacent slices were stacked as three channels and resized to 48 × 48 pixels. The model was trained with the AdamW optimizer (learning rate, $2 \times 10^{-5}$; weight decay, 0.01) for up to 20 epochs, with horizontal and vertical flipping. The training data were split 80:20 at the nodule level, stratified by label, and the checkpoint with the highest validation AUPRC was retained. Because these splits were not grouped by patient, internal validation results of the single models are not reported; the external evaluation is unaffected. The model of Zhuang et al. was originally developed to predict lung cancer diagnosis within 1 year; its output probability was used as the malignancy score.

## Supplementary Methods S5. Report-level model and linear probing

**Report-level model.** Texture phrases used three classes, and the calcification phrase was omitted for nodules with discordant calcification ratings. The contrastive temperature was 0.07. The total loss was $(\lambda L_{mal} + N_f L_{report})/(\lambda + N_f)$ with $\lambda = 2$, which kept the relative weights of malignancy and the findings unchanged. The backbone, MIL pooling, optimization, data splits, and checkpoint selection were the same as for the proposed model.

**Linear probing.** For linear probing, V was extracted with the checkpoint of each fold for the training nodules of that fold and for all nodules in the institutional dataset. Validation nodules were not used because they had been used for checkpoint selection. Features were standardized with the mean and standard deviation of the training nodules. L2-regularized logistic regression without class weighting was fitted in scikit-learn. The regularization strength was fixed at the scikit-learn default (C = 1.0) for all conditions and findings. Texture was modeled with multinomial logistic regression. Nodules with discordant calcification ratings were excluded from the calcification probe. The predicted probabilities of the five fold probes were averaged.

## Supplementary Methods S6. Calibration for the case examples and software

For the case examples (Fig. 2), the averaged scores of the five binary findings were calibrated once with beta calibration fitted on the pooled LIDC-IDRI validation predictions of the five folds. Texture scores were not calibrated. To select examples of errors, calibrated probabilities were dichotomized at 0.5, and texture was assigned to the class with the highest score. This cutoff was used only for describing errors and is not proposed as an operating threshold.

Statistical analyses were performed with Python 3.11 and scikit-learn (version 1.8.0).

## Supplementary Table S1. CT slice thickness

| Slice thickness | LIDC-IDRI (scans) | Institutional dataset (patients) | LUNGx (scans) |
| --- | --- | --- | --- |
| ≤ 1.0 mm | 87 (10.8%) | 159 (68.5%) | 60 (100%) |
| > 1.0 to 2.5 mm | 608 (75.7%) | 1 (0.4%) | 0 |
| > 2.5 mm | 108 (13.4%) | 72 (31.0%) | 0 |

Values are numbers (percentages). LIDC-IDRI values are for the 803 scans used for training. The institutional dataset had one CT examination per patient. LUNGx scans were acquired with a slice thickness of 1.0 mm [3]. All CT volumes were resampled to 1-mm isotropic resolution before view extraction.

## Supplementary Table S2. Class prompts for each finding

Each class was described by a single sentence, without paraphrasing. The same prompts were used for training and evaluation.

| **Finding** | **Class** | **Class prompt** |
| --- | --- | --- |
| Subtlety | Subtle | An extremely faint and nearly invisible nodule with very low contrast. |
| | Obvious | A highly obvious and easily visible nodule with sharp contrast. |
| Lobulation | Absent | A nodule with a smooth, continuous surface and no visible lobular divisions. |
| | Present | A nodule with multiple outward bulges and a scalloped, wavy, or lobulated contour. |
| Sphericity | Elongated | A thin, elongated, and linear needle-like lung lesion. |
| | Round | A perfectly symmetrical, circular, and spherical lung nodule. |
| Margin | Ill-defined | Fuzzy, ill-defined, and blurred margins that blend into the surrounding lung tissue. |
| | Well-defined | Sharp, well-defined, and distinct boundaries with high contrast against the lung. |
| Spiculation | Absent | A smooth lung nodule with well-defined, rounded boundaries and no radiating spikes. |
| | Present | A spiculated lung nodule with radiating lines extending from the margin into the surrounding parenchyma |
| Texture | Ground-glass | Hazy ground-glass opacity with preserved underlying lung vessels and bronchial structures. |
| | Part-solid | A part-solid, mixed-density nodule with both a solid core and ground-glass component; neither purely GGO nor purely solid. |
| | Solid | A completely opaque and homogeneous soft-tissue density that obscures all underlying lung structures. |
| Calcification | Absent | A non-calcified lung nodule without visible internal high-density foci. |
| | Present | A calcified lung nodule with clearly visible, high-density calcific foci. |
| Malignancy | Benign | Imaging findings consistent with a benign lung nodule. |
| | Malignant | Imaging findings suspicious for a malignant lung nodule. |

Prompts are reproduced exactly as used in the implementation. The spiculation-present prompt has no final period. GGO, ground-glass opacity.

## Supplementary Table S3. Loss settings for each output

A multiclass asymmetric loss was applied to each output. The class weight scales the loss of each class. The focusing parameter $\gamma$ down-weights well-classified examples and was shared by the positive and negative terms. A probability margin of 0.05 was applied to the negative term for all outputs. The malignancy loss was weighted 2.0 and each finding loss 1.0 in the total loss.

| Output | Class | $\gamma$ | Class weight |
| --- | --- | --- | --- |
| Subtlety | Subtle | 0 | 5 |
| | Obvious | 1 | 1 |
| Lobulation | Absent | 1 | 1 |
| | Present | 0 | 5 |
| Sphericity | Elongated | 0 | 5 |
| | Round | 1 | 1 |
| Margin | Ill-defined | 0 | 5 |
| | Well-defined | 1 | 1 |
| Spiculation | Absent | 1 | 1 |
| | Present | 0 | 5 |
| Texture | Ground-glass | 0 | 5 |
| | Part-solid | 0 | 5 |
| | Solid | 1 | 1 |
| Calcification | Absent | 1 | 1 |
| | Present | 0 | 5 |
| Malignancy | Benign | 1 | 1 |
| | Malignant | 0 | 1 |

## Supplementary Table S4. Phrases used to compose report-level sentences

In the report-level model, one phrase was selected for each finding according to its binary label (three classes for texture). The phrases were joined in a fixed order. Findings with a missing label, such as discordant calcification ratings, were omitted from the sentence.

| Order | Finding | Class 0 | Class 1 | Class 2 |
|---:|---|---|---|---|
| 1 | Subtlety | subtle | obvious | — |
| 2 | Lobulation | non-lobulated | lobulated | — |
| 3 | Sphericity | elongated | round | — |
| 4 | Spiculation | non-spiculated | spiculated | — |
| 5 | Texture | ground-glass | part-solid | solid |
| 6 | Margin | ill-defined margin | well-defined margin | — |
| 7 | Calcification | without calcification | with calcification | — |

The phrases for findings 1–5 precede the word "nodule", and those for findings 6 and 7 follow it. Example: "Subtle, non-lobulated, elongated, non-spiculated, ground-glass nodule with ill-defined margin, without calcification." Malignancy was not included in the sentence.

## Supplementary Table S5. AUROC for each finding with finding-level supervision and report-level alignment

| Finding | Proposed model | Report-level model |
|---|---|---|
| Spiculation | 0.836 (0.757–0.906) | 0.760 (0.658–0.847) |
| Margin | 0.935 (0.901–0.963) | 0.920 (0.882–0.953) |
| Texture | 0.888 (0.855–0.921) | 0.857 (0.815–0.895) |
| Lobulation | 0.840 (0.766–0.900) | 0.623 (0.489–0.742) |
| Sphericity | 0.747 (0.685–0.807) | 0.740 (0.675–0.802) |
| Calcification | 0.783 (0.627–0.919) | 0.674 (0.515–0.841) |

Values are AUROCs (95% CIs) in the institutional dataset (245 nodules; 244 for spiculation). Finding probabilities were obtained from the trained class prompts for the proposed model and by linear probing for the report-level model (Section 2.5). For texture, the macro-averaged one-versus-rest AUROC is shown. 95% CIs were estimated by patient-level bootstrap resampling (1000 replicates, percentile method), separately for each model. The paired difference was estimated only for the six-finding mean (Table 4); overlap between the two CIs does not represent the uncertainty of the paired difference. These per-finding values are descriptive and were not part of the planned comparison. The numbers of positive and negative nodules are given in Table 1.

## Supplementary Table S6. Confusion matrix for texture in the institutional dataset

| Radiologist label Predicted class | Ground-glass | Part-solid | Solid | Total |
|---|---:|---:|---:|---:|
| Ground-glass | 13 | 18 | 1 | 32 |
| Part-solid | 18 | 45 | 20 | 83 |
| Solid | 0 | 7 | 123 | 130 |
| Total | 31 | 70 | 144 | 245 |

The predicted class was the class with the highest score (mean of the five fold models, without calibration). Agreement was 181 of 245 nodules (73.9%). The predicted class may be affected by class imbalance in the training data, in which solid nodules predominated; the AUROC is not affected by this choice.

## Supplementary Table S7. Disagreement among LIDC-IDRI readers relative to the training-label cutoffs

| Finding | Nodules (n) | Ratings on both sides of the cutoff, n (%) | Mean rating within 0.5 of the cutoff, n (%) |
| --- | ---: | ---: | ---: |
| Spiculation | 1880 | 276 (14.7) | 68 (3.6) |
| Lobulation | 1880 | 349 (18.6) | 76 (4.0) |
| Margin | 1880 | 796 (42.3) | 341 (18.1) |
| Sphericity | 1880 | 1076 (57.2) | 611 (32.5) |
| Texture | 1880 | 830 (44.1) | 598 (31.8) |

Individual reader ratings (1–5) of the 1880 training nodules, each rated by at least two readers. For lobulation, margin, sphericity, and spiculation, the training-label cutoff was a mean rating of 3.5; ratings on both sides means at least one rating of 3 or lower and at least one of 4 or higher, and a mean within 0.5 of the cutoff means a mean between 3 and 4, exclusive. For texture, the cutoffs were 1.5 (ground-glass vs part-solid) and 4.5 (part-solid vs solid); ratings crossed 1.5 only in 85 nodules (4.5%), 4.5 only in 675 (35.9%), and both in 70 (3.7%). Calcification was not analyzed because its LIDC-IDRI categories are not ordinal. Nodules were rated by two ($n = 488$), three ($n = 481$), four ($n = 897$), or five or more ($n = 14$) readers; nodules with more readers have more opportunities for ratings on both sides of a cutoff. The model outputs were not used.

## Supplementary Fig. S1

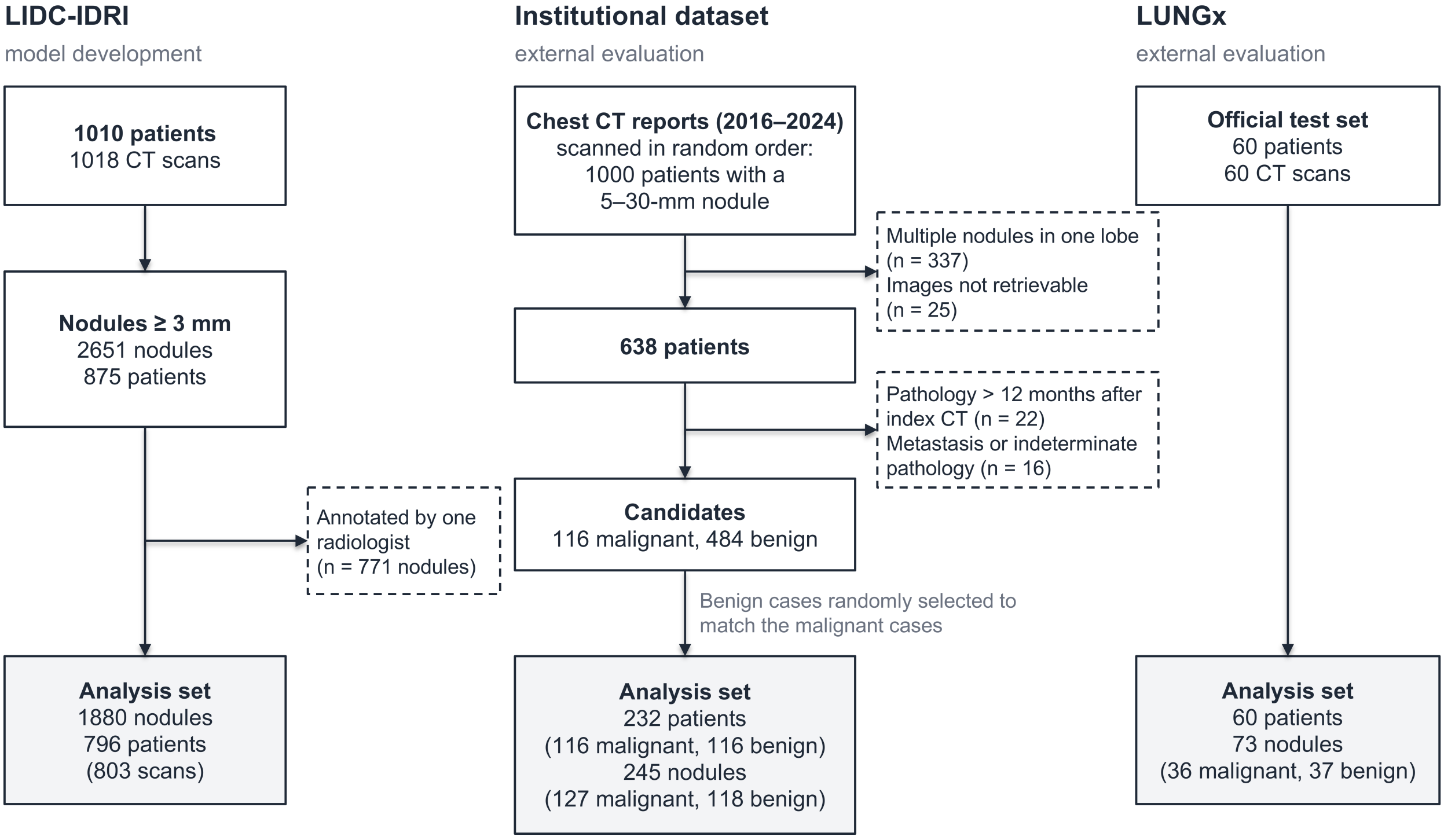

**Supplementary Fig. S1.** Selection of the three datasets. LIDC-IDRI was used for model development, and the institutional dataset and the LUNGx test set were used for external evaluation. In LIDC-IDRI, nodules annotated by only one radiologist were excluded because the reference labels required ratings from at least two radiologists. In the institutional dataset, malignant cases had primary lung cancer confirmed pathologically within 12 months of the index CT, and benign cases had no malignant diagnosis for at least 1 year. Benign cases were randomly selected to match the number of malignant cases. Details are given in Section 2.2 and Supplementary Methods S1.